\documentclass[a4paper]{spie}  %>>> use this instead for A4 paper
\usepackage{amsmath,amsfonts,amssymb}
\usepackage{graphicx}
\usepackage[colorlinks=true, allcolors=blue]{hyperref}

\title{Phase sensing with the modified Mach-Zehnder Nuller}

\author[a]{Romain Laugier}
\author[b]{Lucas Labadie}
\author[a]{Denis Defrère}
\author[c]{Guillermo Martin}
\author[d]{Marc-Antoine Martinod}
\affil[a]{Institute of Astronomy, KU Leuven, Celestijnenlaan 200D, 3001 Leuven, Belgium email \href{mailto:romain.laugier@kuleuven.be}{romain.laugier@kuleuven.be}}
\affil[b]{I. Physikalisches Institut, Unverstät zu Köln, Germany}
\affil[c]{Univ. Grenoble Alpes, CNRS, IPAG}
\affil[d]{Université Côte d'Azur, Observatoire de la Côte d'Azur, CNRS, Laboratoire Lagrange}

\authorinfo{Further author information: (Send correspondence to R.L.)\\R.L.: E-mail: romain.laugier@kuleuven.be, Telephone: +336 82 91 47 05}

\begin{document} 
\maketitle

\begin{abstract}
Now, as the aim of ESA is set by the Voyage 2050 report on the characterization of rocky temperate exoplanets, nulling interferometry appears once again to be the only viable approach to fulfill this ambitious objective.
Although nullers have diversified since 1978, their primary function has remained to exclude the on-axis stellar light while transmitting off-axis light to scientific outputs, and this remains effective only when the input beam phase can be precisely controlled. Reaching earth-like exoplanets at 10pc will require a control to the order of 1nm in piston and 0.1 percent in intensity. While a separate fringe tracker operating in a different band is assumed to be crucial for this purpose, the non-common path is a known limitation, lending value to beam-combiners that may offer local sensing of phase. The low luminosity of rocky temperate planets is also an important design driver, pushing to retain as much as possible of the off-axis light for the science output.
With this work, we demonstrate how this sensing ability arises in the beam combination, and how it fundamentally comes at the cost of science throughput. We then propose a novel alteration to the modified Mach-Zehnder topology (Serabyn 2001\cite{Serabyn2001}) to bring sensing capabilities by recycling light already shed by the combiner to balance intensity. This new option offers pivotal new architecture options for fine piston control accuracy and null maintenance with low overheads.
\end{abstract}


\section{INTRODUCTION}
\label{sec:intro}  % \label{} allows reference to this section
    Characterization of Earth-like planets has been a long-term driver of exoplanet science. With ambitious space mission projects like Habitable Worlds Observatory (HWO) and the Large Interferometer for Exoplanets (LIFE), this ambition has never been so directly formulated. HWO is centered on a coronagraphic instrument and a large diameter telescope targeting visible light spectrum reflected by the planets. LIFE aims at obtaining thermal emission light from temperate planets in the mid infrared, which pushes the mission to an interferometer with baselines of tens of meters.

    In both cases, the capability to overcome the large contrast between the star and the planets is based on using a specialized instrument rejecting the stellar (on-axis) light away from the science channel by a control of the phase of the wavefront gathered by its aperture(s). For the visible light, a contrast of $10^{-10}$ requires a wavefront control to about $\sim 10$ pm is required; for mid-infrared, a contrast of $10^{-7}$ requires a wavefront control of about $\sim 1$ nm. But the underlying physics and operating principles are shared.

    To obtain this sort of precision and stability, active close-loops methods are used. While they are called adaptive optics in the case of continuous pupils and fringe tracking in the case of more sparse collectors, they share most of their properties and limitations. One of the key fundamental elements dictating the architecture of these high-contrast missions is property that has seldom been expressed in the literature : the idea that rejecting starlight to collect planet light makes the instrument incapable to sense the wavefront errors that lead to parasitic leakage terms due to a sign degeneracy.

    This fundamental limitation and its workarounds have been pivotal in high-contrast instrument architecture. 
    In this work, we explore some of the compromise entailed at the heart of a nulling beam-combiner.

    The modified Mach-Zehnder combiners boast deep and achromatic nulling but has only been proposed for bulk optics combination. After proposing a design of such a combiner for integrated optics, we propose further modifications to allow fringe sensing without compromising on the throughput.

\section{MODIFIED MACH-ZEHNDER NULLER}
    \subsection{BASE PRINCIPLE}
\begin{figure}
            \centering
            \includegraphics[width=0.3\linewidth]{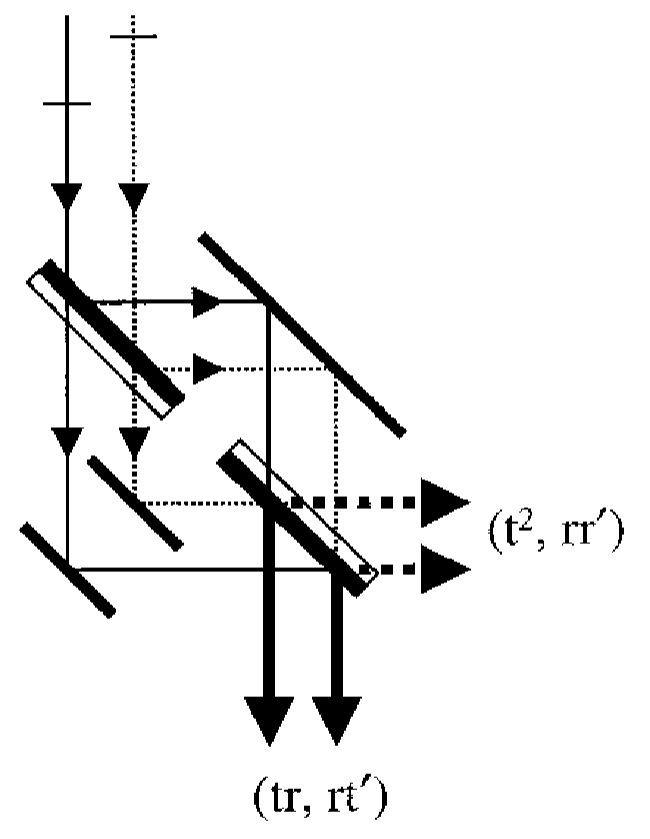}
            \caption{Optical schematic of the MMZ (credit Serabyn and Colavita, 2001 \cite{Serabyn2001}) showing the different so-called symmetrical architectures compatible with equal mixing of the beams to the science channel.}
            \label{fig:mmz_serab}
        \end{figure}

        Obtain a deep interferometric null from a pair of collected beams requires that the science outputs receive precisely balanced contributions from both input beams. The modified Mach-Zehnder (MMZ) arrangement proposed by Serabyn and Colavita \cite{Serabyn2001} showed in Fig.\ref{fig:mmz_serab} has been a leading solution put forward for several ground-based and space missions like the Keck nuller \cite{Mennesson2003}, DARWIN \cite{Leger2007} and TPFI \cite{Martin2012}.

        Contrary to a normal Mach-Zehnder interferometer, the goal is to recombined two beams, and the balancing of the contributions is obtained by having both beams pass twice in the beamsplitters, once in each direction. This way, both contributing beams are affected by a transmision and a reflection, giving them the same throughput as long as the beamsplitters have identical beamsplitting properties. As such, any imbalance inherent to the splitting affects throughput instead of null depth performance, as seen in section \ref{sec:appli}.

\begin{figure}
            \centering
            \includegraphics[width=0.9\linewidth]{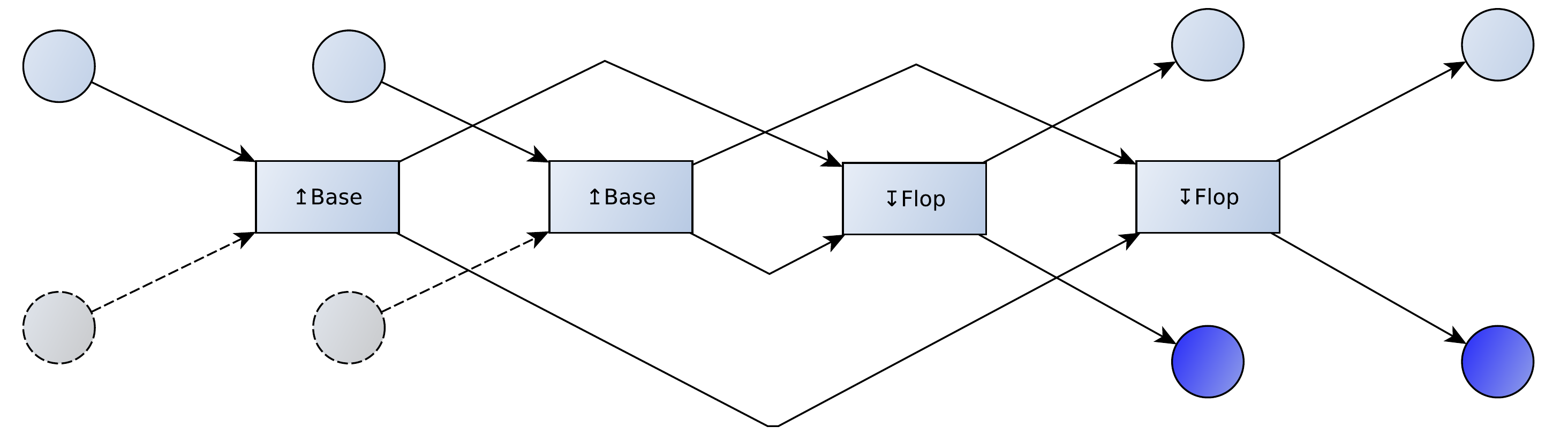}\\
            \includegraphics[width=0.6\linewidth]{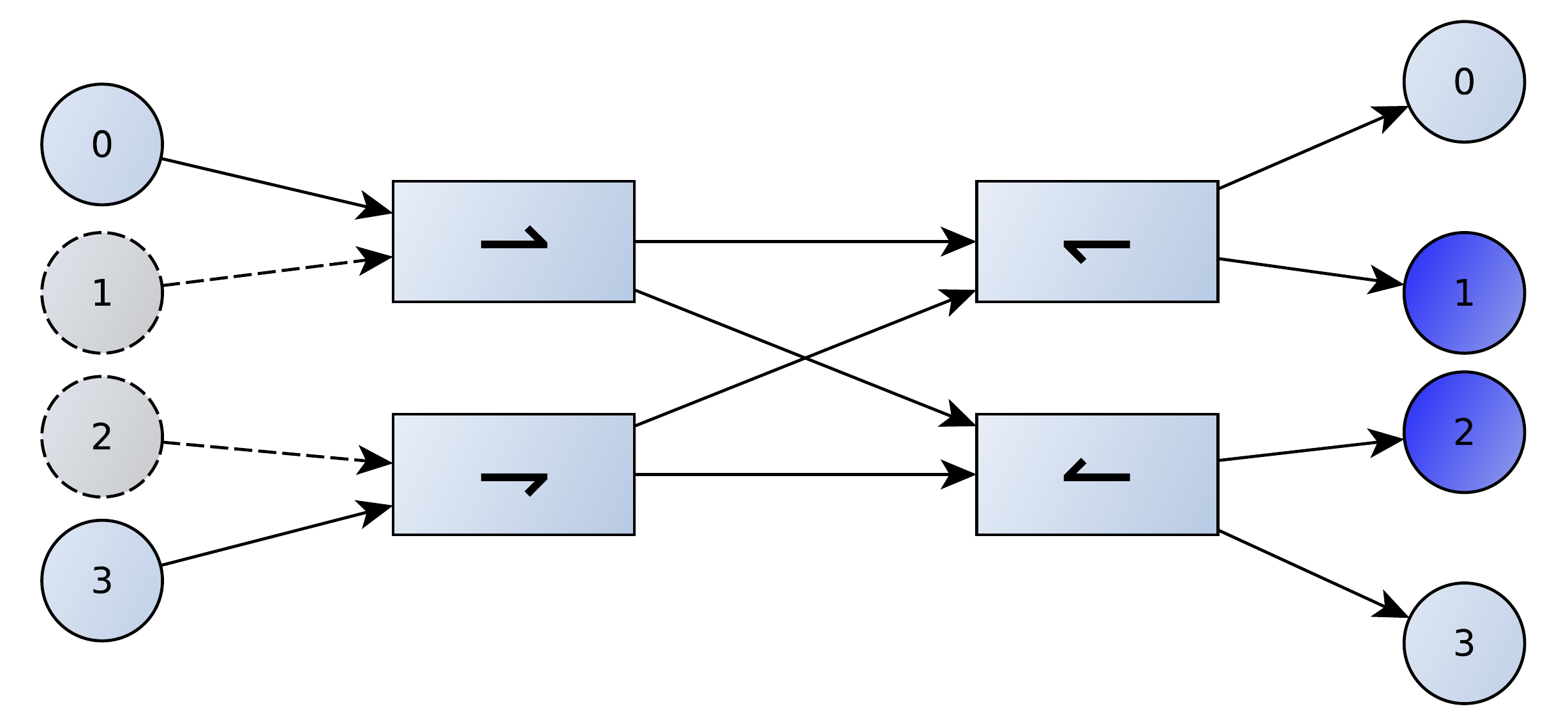}
            \caption{Top: Example layout of a integrated optics MMZ, best matching the bulk-optics configuration. The direction of the half-arrows indicate the orientation of the couplers. Bottom: a modified arrangement of the IO MMZ, minimizing the number of crossover between waveguides. This configuration highlights the overall symmetry. Outputs in dark blue are selected to be the balanced dark outputs.}
            \label{fig:arranged_schematic}
        \end{figure}

        Given that such designs are meant to operate with a single mode spatial filter, this device may also be modeled as integrated optics. We propose such an equivelent design in integrated optics following the schematics of Fig. \ref{fig:arranged_schematic}. The building block beam-combiners can be any of the classical technical solutions and can be modelled for an arbitrary wavelength by the matrix $\boldsymbol{M}_c$ :
        \begin{equation}
            \boldsymbol{M}_c = \left[\begin{matrix}\sqrt{\sigma} & - \sqrt{\tau} e^{- j \left(\Delta - \frac{\pi}{2}\right)}\\\sqrt{\tau} e^{-j \left(\Delta - \frac{\pi}{2}\right)} & \sqrt{\sigma} e^{-2j \left(\Delta - \frac{\pi}{2}\right)}\end{matrix}\right],
        \end{equation}
        where $\sigma$ and $\tau$ are the reflection and transmission coefficients for a beamsplitter, or the cross and bar coefficients for a photonic coupler, and $\Delta$ is the associated phase term.
        
        The layout is used to compute the matrix of the global combiner:
        \begin{equation}
            \boldsymbol{M}_{raw} = \\
            \left[\begin{matrix}\sigma e^{- 2.0 j \left(\Delta - \frac{\pi}{2}\right)} & - \sqrt{\sigma} \sqrt{\tau} e^{- 3.0 j \left(\Delta - \frac{\pi}{2}\right)} & \sqrt{\sigma} \sqrt{\tau} e^{- 3.0 j \left(\Delta - \frac{\pi}{2}\right)} & \tau e^{- 2.0 j \left(\Delta - \frac{\pi}{2}\right)}\\- \sqrt{\sigma} \sqrt{\tau} e^{- j \left(\Delta - \frac{\pi}{2}\right)} & \tau e^{- 2 j \left(\Delta - \frac{\pi}{2}\right)} & \sigma e^{- 2.0 j \left(\Delta - \frac{\pi}{2}\right)} & \sqrt{\sigma} \sqrt{\tau} e^{- 1.0 j \left(\Delta - \frac{\pi}{2}\right)}\\\sqrt{\sigma} \sqrt{\tau} e^{- 1.0 j \left(\Delta - \frac{\pi}{2}\right)} & \sigma e^{- 2.0 j \left(\Delta - \frac{\pi}{2}\right)} & \tau e^{- 2 j \left(\Delta - \frac{\pi}{2}\right)} & - \sqrt{\sigma} \sqrt{\tau} e^{- j \left(\Delta - \frac{\pi}{2}\right)}\\\tau e^{- 2.0 j \left(\Delta - \frac{\pi}{2}\right)} & \sqrt{\sigma} \sqrt{\tau} e^{- 3.0 j \left(\Delta - \frac{\pi}{2}\right)} & - \sqrt{\sigma} \sqrt{\tau} e^{- 3.0 j \left(\Delta - \frac{\pi}{2}\right)} & \sigma e^{- 2.0 j \left(\Delta - \frac{\pi}{2}\right)}\end{matrix}\right]
        \end{equation}

    \subsection{NUMERICAL APPLICATION}\label{sec:appli}
\begin{figure}
            \centering
            \includegraphics[width=0.45\linewidth]{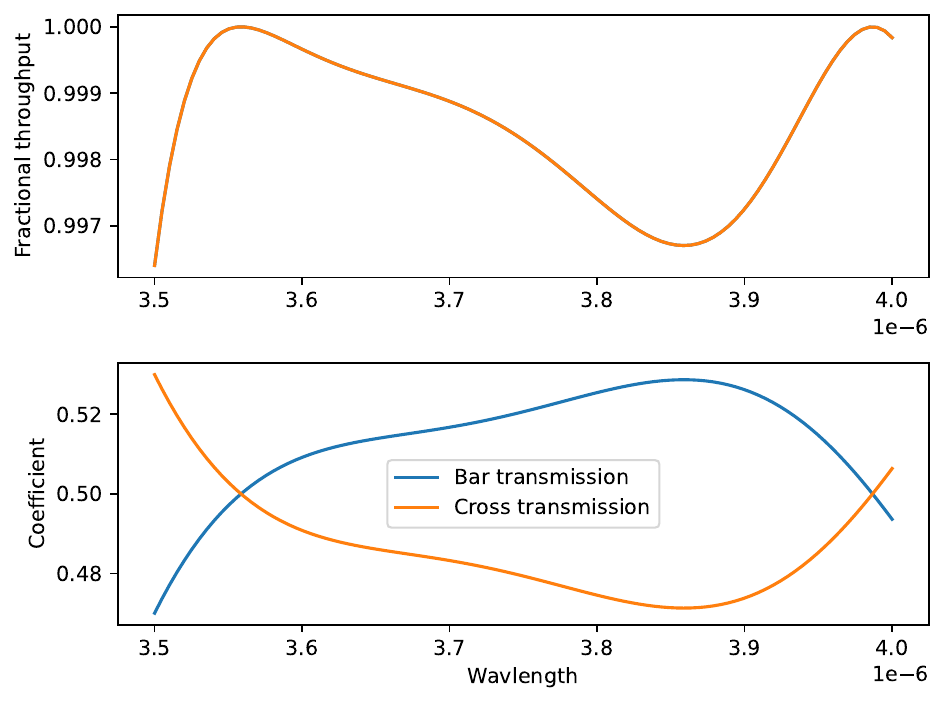}
            \caption{Top: the transmission of the scientific outputs of the IO MMZ for the given example. Bottom, the coupling coefficients of the initical elementary combiner. The throughput on the science (i.e. dark channel is related to the initial balancing of the coupling coefficients).}
            \label{fig:balance_throughput}
        \end{figure}

        Based on this model, one can input the values of the individual component. Here, we propose a numerical application for the numerical model of the L-band couplers used in the Asgard/NOTT instrument\cite{Laugier2023,Sharma2020}. These are made of directional couplers obtained by ultrafast laser inscription in GLS glass, and are well corrected in amplitude balancing between 3.5 and 4.0 µm, as represented in Fig. \ref{fig:balance_throughput}.

    \subsection{LEVERAGING THE BRIGHT OUTPUTS}
\begin{figure}
            \centering
            \includegraphics[width=0.45\linewidth]{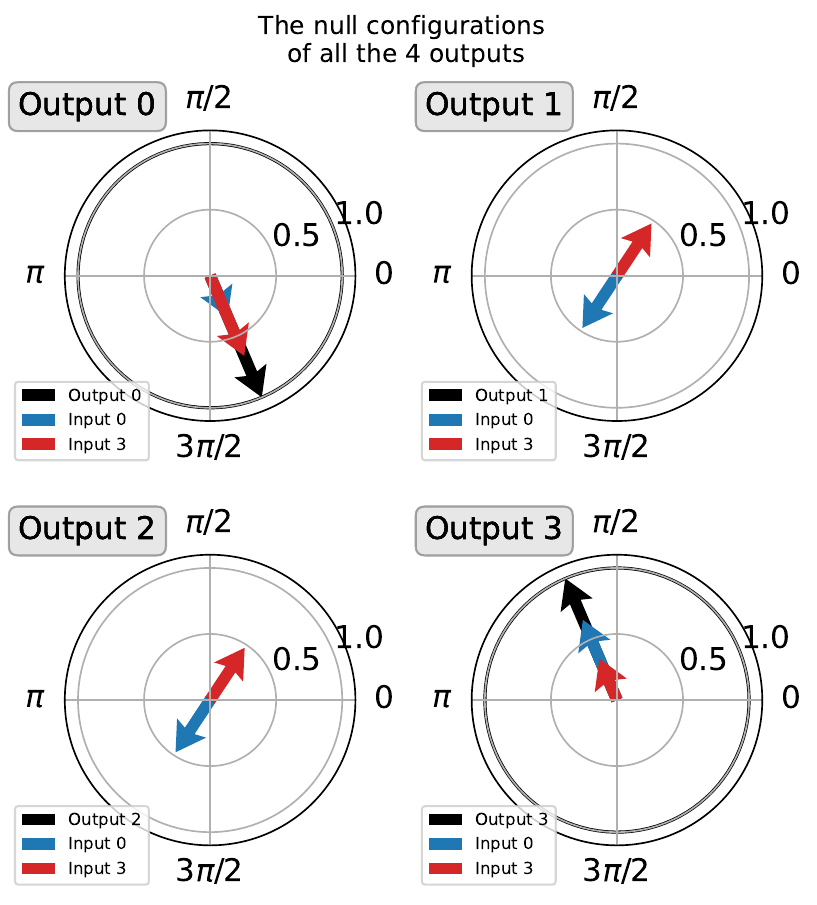}
            \caption{The initial IO MMZ at wavelength of $3.40 \mu m $. By construction, obtaining nulls on outputs 1 and 2 leads to cophased sum at the outputs 0 and 3.}
            \label{fig:arrow_degen}
        \end{figure}

        To understand the behavior of this combiner, one can plot the complex amplitude transfer matrix, showing the complex phasors corresponding to the different contributions to the different outputs. This plot, shown in fig. \ref{fig:arrow_degen} shows that both dark outputs have perfectly balanced contributions onto the dark outputs. It also shows that the bright outputs contain imbalanced contributions of the inputs, but that they are perfectly cophased. With their contributions cophased, the first derivative of the output intensity around the null is zero.

\begin{figure}
            \centering
            \includegraphics[width=0.9\linewidth]{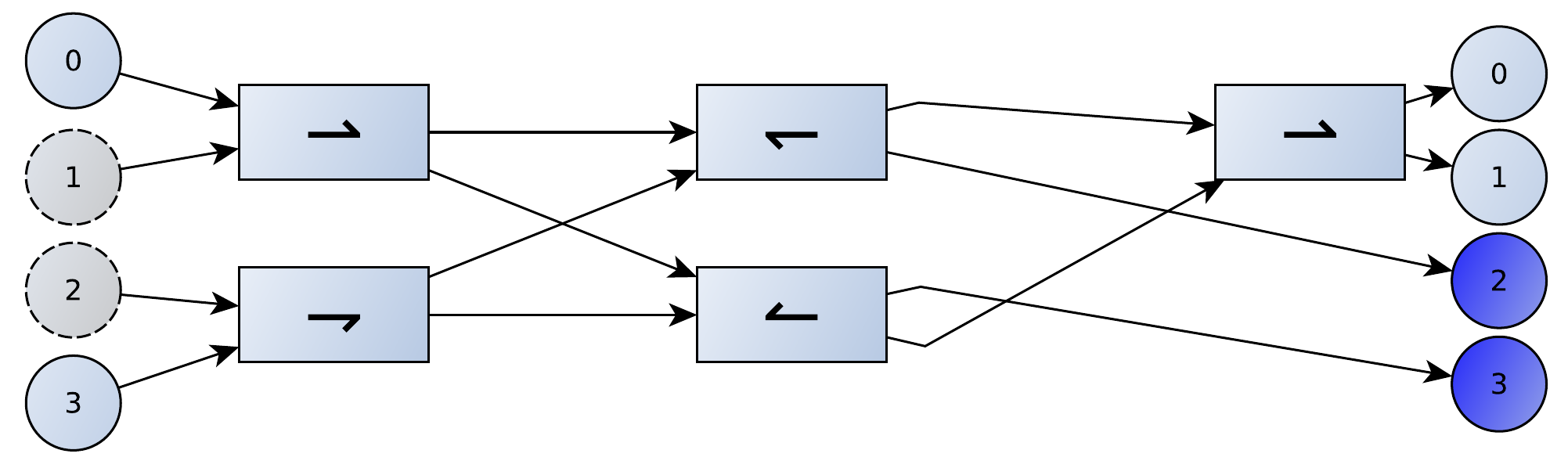}
            \caption{Layout of the proposed sensing architecture for a IO MMZ. Producing interference of the bright outputs offers is here more complicated than in the initial layout illustrated by Figure \ref{fig:arranged_schematic}, as it requires crossing of the dark outputs, but mitigation strategies can be implemented.}
            \label{fig:schematic_modified}
        \end{figure}

        However, since the contributions are imbalanced in opposite ways (input 3 is dominant in output 0 while input 0 is dominant in output 3), combining the two outputs together in an extra stage as shown in fig. \ref{fig:schematic_modified} will break this degeneracy, while leaving the dark outputs untouched.

\begin{figure}
            \centering
            \includegraphics[width=0.45\linewidth]{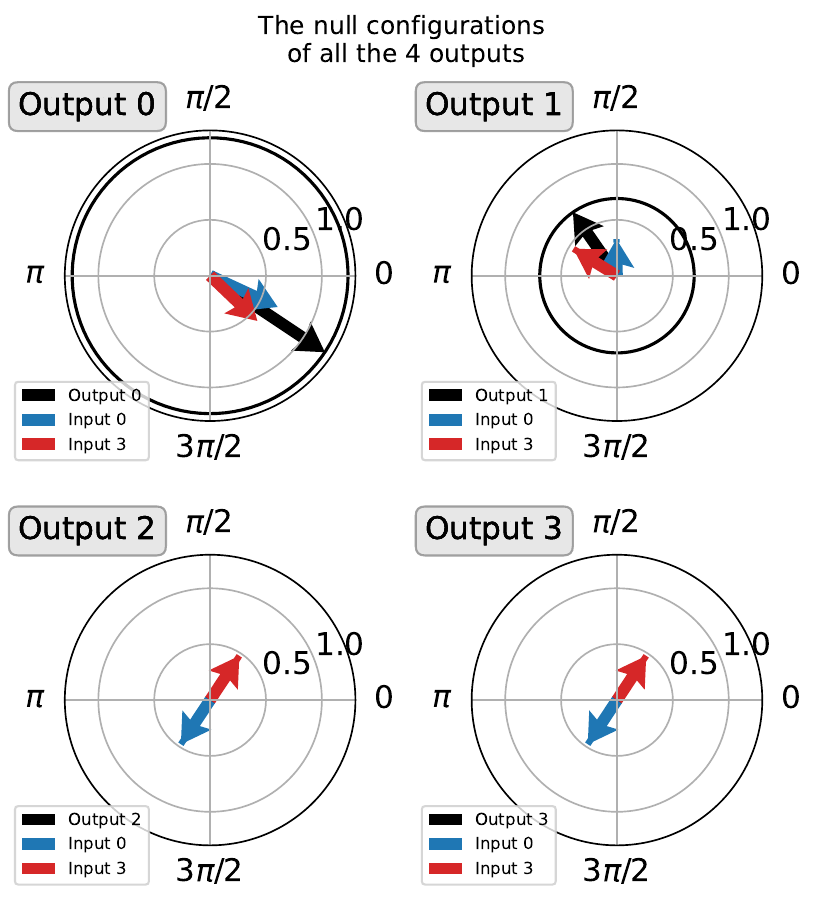}
            \includegraphics[width=0.45\linewidth]{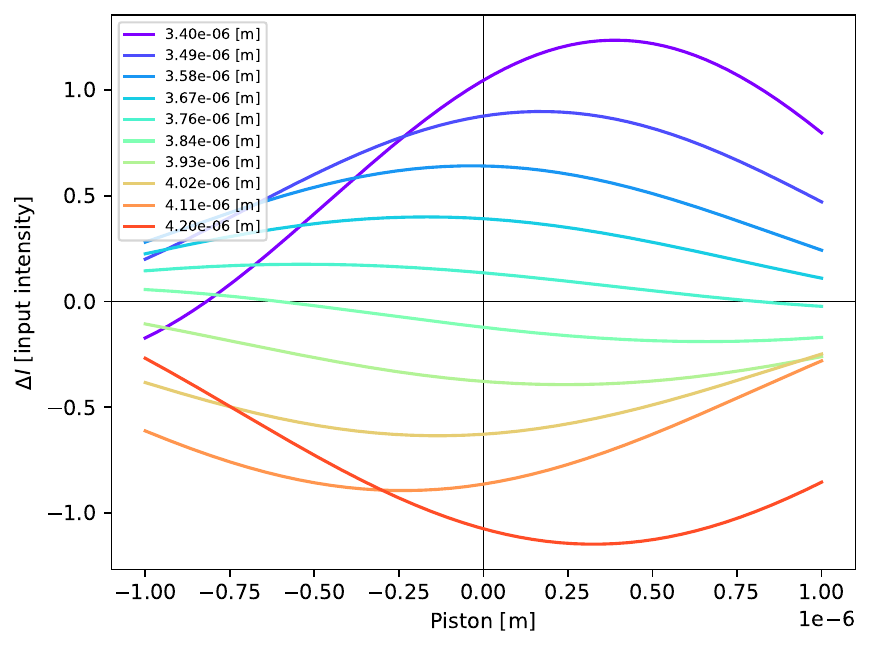}
            \caption{Left: The modified IO MMZ at $3.40 \mu m $. With the modification the sum of contribution phasors of unequal modulus leads to coherent sums of different phases at outputs 0 and 1, lifting the degeneracy and allowing input phase sensing on these ouptuts. Right: the intensity difference $\Delta I $ between the sensing outputs while the input optical path is scanned by $\pm1 \mu m$ around the null. For many wavelengths, the slope is small, but it becomes larger the farther away the individual couplers are from being balanced.}
            \label{fig:arrow_modified_degen}
        \end{figure}

        Indeed, in figure \ref{fig:arrow_modified_degen} the bright outputs which are now 0 and 1 are made up of a better balanced contribution of the same input, this time with a non-zero relative phase.

         This can be further illustrated by the plotting the difference of output intensity for the combiner at different wavelengths of the model around the null, as shown on the right pane of figure \ref{fig:arrow_modified_degen}. At piston 0, where the ideal null is reached, the different wavelengths behave differently, and the wavenlengths that were most imbalanced in the elementary combiners have the highest first derivative to piston and are therefore the most sensitive to use for fringe tracking. To make the effect more visible, we have plotted here wavelengths slightly beyond the nominal definition of the our model, where the imbalance is most pronounced.

        The amount by which the degeneracy is lifted directly depends on the imbalance of the combiners, and therefore on the potential off-axis throughput for the science channels.
    
\section{CONCLUSIONS}
    The design of efficient and well-balance beam combiners is crucial for nulling interferometric observations of exoplanets and is paired with the need to fine tune and stabilize of the relative phase of the input beams is an additional challenge 
    With this work, we propose a design of the Modified Mach-Zehnder nuller which can be manufactured in integrated optics. Modelling this design reveals that the phase information on the bright outputs is normally degenerate, but that the degeneracy can be lifted by combining them together again. This offers new architecture possibilities both for integrated optics and for bulk optics combiners to leverage near common-path fringe sensing during science integration.

    With our numerical application, we show a direct dependency of the phase sensitivity with the initial imbalance of the splitter. This illustrates how the phase sensitivity is comes a the cost of some potential off-axis throughput from the science outputs. This applies to a variety of combiners, including coronagraphs. In the case of the MMZ nuller presented here, this cost is already paid in order to balance the contributions to the dark outputs, and is recycled for sensing. This could have direct applications to Asgard/NOTT\cite{Laugier2023}, the LIFE space mission\cite{Quanz2022a}, and is being considered for the Exoplanet Explorer concept \cite{Loicq2024}.
 
\acknowledgments % equivalent to \section*{ACKNOWLEDGMENTS}       
 
    R.L. has received funding from the Research Foundation - Flanders (FWO) under the grant number 1234224N. D. D. received funding from the European Research Council (ERC) under the European Union's Horizon 2020 research and innovation program (grant agreement CoG - 866070).

% References
\bibliography{mmz} % bibliography data in report.bib

\begin{thebibliography}{1}

\bibitem{Serabyn2001}
Serabyn, E. and Colavita, M.~M., ``Fully symmetric nulling beam combiners,''
  {\em Appl. Opt.}~{\bf 40}(10),  1668 (2001).

\bibitem{Mennesson2003}
Mennesson, B., Crawford, S.~L., Serabyn, E., Martin, S., {Creech-Eakman}, M.,
  and Hardy, G., ``Laboratory performance of the {{Keck Interferometer}}
  nulling beam combiner,'' ~{\bf 539},  525--528 (Oct. 2003).

\bibitem{Leger2007}
Leger, A. and Herbst, T., ``{{DARWIN}} mission proposal to {{ESA}},'' (July
  2007).

\bibitem{Martin2012}
Martin, S., Booth, A., Liewer, K., Raouf, N., Loya, F., and Tang, H., ``High
  performance testbed for four-beam infrared interferometric nulling and
  exoplanet detection,'' {\em Appl. Opt.}~{\bf 51}(17),  3907--3921 (2012).

\bibitem{Laugier2023}
Laugier, R., Defr{\`e}re, D., Woillez, J., {Courtney-Barrer}, B., Dannert,
  F.~A., Matter, A., Dandumont, C., Gross, S., Absil, O., Bigioli, A., Garreau,
  G., Labadie, L., Loicq, J., Martinod, M.-A., Mazzoli, A., Raskin, G., and
  Sanny, A., ``Asgard/{{NOTT}}: {{{\emph{L}}}} -band nulling interferometry at
  the {{VLTI}}: {{I}}. {{Simulating}} the expected high-contrast performance,''
  {\em Astron. Astrophys.}~{\bf 671},  A110 (Mar. 2023).

\bibitem{Sharma2020}
Sharma, T.~K., Labadie, L., Strixner, D., Gross, S., Gretzinger, T., Quanz,
  S.~P., Defr{\`e}re, D., Ahmed, S., and Withford, M.~J., ``Towards the
  development of mid-infrared integrated optics in the renewed context of
  high-contrast interferometry,'' {\em Proc. SPIE}~{\bf 11446}(December 2020),
  10pp (2020).

\bibitem{Quanz2022a}
Quanz, S.~P., Ottiger, M., Fontanet, E., Kammerer, J., Menti, F., Dannert, F.,
  Gheorghe, A., Absil, O., Airapetian, V.~S., Alei, E., Allart, R.,
  Angerhausen, D., Blumenthal, S., Buchhave, L.~A., Cabrera, J.,
  {Carri{\'o}n-Gonz{\'a}lez}, {\'O}., Chauvin, G., Danchi, W.~C., Dandumont,
  C., Defr{\'e}re, D., Dorn, C., Ehrenreich, D., Ertel, S., Fridlund, M.,
  Garc{\'i}a~Mu{\~n}oz, A., Gasc{\'o}n, C., Girard, J.~H., Glauser, A.,
  Grenfell, J.~L., Guidi, G., Hagelberg, J., Helled, R., Ireland, M.~J.,
  Janson, M., Kopparapu, R.~K., Korth, J., Kozakis, T., Kraus, S., L{\'e}ger,
  A., Leedj{\"a}rv, L., Lichtenberg, T., {Lillo-Box}, J., Linz, H., Liseau, R.,
  Loicq, J., Mahendra, V., Malbet, F., Mathew, J., Mennesson, B., Meyer, M.~R.,
  Mishra, L., Molaverdikhani, K., Noack, L., Oza, A.~V., Pall{\'e}, E.,
  Parviainen, H., Quirrenbach, A., Rauer, H., Ribas, I., Rice, M., Romagnolo,
  A., Rugheimer, S., Schwieterman, E.~W., Serabyn, E., Sharma, S., Stassun,
  K.~G., Szul{\'a}gyi, J., Wang, H.~S., Wunderlich, F., Wyatt, M.~C., and {LIFE
  Collaboration}, ``Large {{Interferometer For Exoplanets}} ({{LIFE}}). {{I}}.
  {{Improved}} exoplanet detection yield estimates for a large mid-infrared
  space-interferometer mission,'' {\em Astron. Astrophys.}~{\bf 664},  A21
  (Aug. 2022).

\bibitem{Loicq2024}
Loicq, J., Defr{\`e}re, D., Laugier, R., Saathof, R., Bouwmeester, J., Piron,
  P., Potin, S., Dandumont, C., Moreau, V., Borguet, B., Hallibert, P., Alaluf,
  D., Escudero, I., Lueftinger, T., Mennesson, B., and Danchi, W., ``Single
  spacecraft nulling interferometer for exoplanets: Preliminary concepts,''
  {\em Proc SPIE}~{\bf 13095},  1309536 (Aug. 2024).

\end{thebibliography}
\bibliographystyle{spiebib} % makes bibtex use spiebib.bst

\end{document}